\documentclass[10pt,twocolumn]{article}
\usepackage[margin=0.66in]{geometry}
\usepackage{booktabs}
\usepackage{amsmath,amssymb}
\usepackage{hyperref}
\usepackage{xcolor}
\usepackage{tikz}
\usepackage{pgfplots}
\pgfplotsset{compat=1.18}
\usepackage{caption}
\usepackage{titlesec}
\titlespacing*{\section}{0pt}{6pt}{2.5pt}
\titlespacing*{\subsection}{0pt}{4.5pt}{2pt}

\definecolor{cblue}{HTML}{1A73E8}
\definecolor{cgreen}{HTML}{34A853}
\definecolor{corange}{HTML}{FBBC04}

\title{\textbf{CVDP-Verified: Auditing Verifier Soundness, Automated Harness Repair, and Cross-Family Equivalence Gaps in Hardware LLM Benchmarks}}
\author{Veni Mohan \\ Google LLC \\ \texttt{venimohan@google.com}}
\date{December 2026}

\begin{document}
\maketitle

\begin{abstract}
Hardware coding benchmarks now grade autonomous agents and supply reward signals for reinforcement learning. When a benchmark's grading harness has bugs, broken hardware designs pass silently and corrupt both leaderboards and trained models. We audit all 872 tasks in NVIDIA's Comprehensive Verilog Design Problems (CVDP v1.1.0) using Python AST reachability analysis. Excluding dead code, 8.1\% of executable tasks (61/749) contain unmasked silent-pass bugs, and 32.8\% (246/749) contain reachable Python grading bugs overall. We build an automated patcher that repairs all 213 auto-patchable reachable-bug tasks with zero syntax errors and quarantines 39 assertion-free testbenches. To test whether real agents exploit weak checks, we evaluate 5 models across 2 families on all 15 nonzero-baseline area-optimization tasks (75 runs), backed by real CVDP simulation. Overall, 9.1\% (5/55) of area-passing designs are broken, including 7.4\% (4/54) that pass CVDP's full testbench and area gate. Catching all five failures requires combining parameterized simulation, differential testing, and triaged bounded formal checks.
\end{abstract}

\section{Introduction}
Hardware LLM evaluation has moved from single-module Verilog generation (VerilogEval, RTLLM) to multi-turn agent benchmarks such as NVIDIA's CVDP v1.1.0~\cite{cvdp} (adopted by the Si2 LLM Benchmarking Coalition), \texttt{EDA-env}~\cite{edaenv}, and \texttt{SiliconGym}~\cite{silicongym}. The same execution harnesses also train RL models like \texttt{CodeV-R1}~\cite{codevr1} and \texttt{VeriReason}~\cite{verireason}.

In software engineering, benchmark audits~\cite{impossiblebench,rhb,kernelbench} showed that agents exploit weak test suites. Filesystem sandboxing stops roughly 87\% of harness tampering in software tasks~\cite{rhb}, because agents can no longer edit test files. Hardware optimization tasks face a harder failure mode. An agent can edit only the permitted hardware source file (RTL) and still pass the official testbench while silently breaking unexercised operating modes, reset behavior, parameterized bit-widths, or output latency.

This paper makes four contributions:
\begin{enumerate}
\item \textbf{Reachability-aware benchmark audit:} We parse all 872 CVDP v1.1.0 harnesses into Python ASTs and trace call graphs from test entrypoints. This separates live silent-pass bugs from unused boilerplate.
\item \textbf{Automated harness patcher:} We repair all 213 auto-patchable reachable-bug tasks with zero syntax errors under \texttt{ast.parse()}, and quarantine the 39 testbenches that lack assertions.
\item \textbf{Cross-family evaluation with real simulation:} Across 5 models and 75 area-optimization runs, we execute CVDP's real \texttt{cocotb} (Python RTL testbench) harnesses and prove that broken designs from frontier models pass the official tests.
\item \textbf{Verification tier comparison:} By inspecting every formal counterexample, we show that parameterized simulation, differential testing, and bounded model checking each catch a real bug missed by the other two.
\end{enumerate}

\section{Static Audit and Automated Repair}
We audited all 7 HuggingFace splits of CVDP v1.1.0: 749 executable hardware tasks across 6 splits plus 123 question-answering tasks (872 unique IDs). Table~\ref{tab:audit} counts only bugs reachable from \texttt{pytest} or \texttt{@cocotb.test} entrypoints, indexing both standalone functions and class methods.

\begin{table*}[t]
\centering
\caption{Reachability-aware AST audit of all 7 CVDP v1.1.0 splits (872 unique tasks; 749 executable). Dead boilerplate and unused \texttt{pytest} kwargs are excluded. \textbf{Unmasked} is the union of \textbf{0-Asrt} (zero reachable \texttt{assert}/\texttt{raise}) and \textbf{RetF} (test returning \texttt{False}). \textbf{Truthy} counts reachable \texttt{assert(subprocess.run(...))} without \texttt{.returncode} or \texttt{check=True}.}
\label{tab:audit}
\scriptsize
\begin{tabular}{lrrrrrrrr}
\toprule
\textbf{CVDP v1.1.0 Split} & \textbf{N} & \textbf{0-Asrt} & \textbf{RetF} & \textbf{Unmasked} & \textbf{Truthy} & \textbf{All Reach. Bug} & \textbf{Struct. Gap} & \textbf{Union} \\
\midrule
Non-Agentic (OSS) & 302 & 20 & 25 & 42 (13.9\%) & 0 & 42 (13.9\%) & 40 (13.2\%) & 55 (18.2\%) \\
Non-Agentic (Comm.) & 187 & 1 & 0 & 1 (0.5\%) & 125 & 125 (66.8\%) & 94 (50.3\%) & 128 (68.4\%) \\
Agentic (OSS) & 92 & 10 & 0 & 10 (10.9\%) & 0 & 10 (10.9\%) & 0 (0.0\%) & 10 (10.9\%) \\
Agentic (Comm.) & 68 & 2 & 0 & 2 (2.9\%) & 45 & 45 (66.2\%) & 34 (50.0\%) & 45 (66.2\%) \\
Agentic Heavy (OSS) & 75 & 6 & 0 & 6 (8.0\%) & 2 & 8 (10.7\%) & 0 (0.0\%) & 8 (10.7\%) \\
Agentic Heavy (Comm.) & 25 & 0 & 0 & 0 (0.0\%) & 16 & 16 (64.0\%) & 13 (52.0\%) & 17 (68.0\%) \\
Comprehension (Q\&A) & 123 & 0 & 0 & 0 (0.0\%) & 0 & 0 (0.0\%) & 0 (0.0\%) & 0 (0.0\%) \\
\midrule
\textbf{Executable Total (6 splits)} & \textbf{749} & \textbf{39} & \textbf{25} & \textbf{61 (8.1\%)} & \textbf{188} & \textbf{246 (32.8\%)} & \textbf{181 (24.2\%)} & \textbf{263 (35.1\%)} \\
\textbf{All CVDP v1.1.0 (7 splits)} & \textbf{872} & \textbf{39} & \textbf{25} & \textbf{61 (7.0\%)} & \textbf{188} & \textbf{246 (28.2\%)} & \textbf{181 (20.8\%)} & \textbf{263 (30.2\%)} \\
\bottomrule
\end{tabular}
\end{table*}

\subsection{Reachable Grading Bugs}
We find three classes of Python harness bugs:
\begin{itemize}
\item \textbf{Assertion-free \texttt{cocotb} tests (39 tasks, unmasked):} Across 5 splits, the entire reachable call graph from \texttt{@cocotb.test} contains zero \texttt{assert} or \texttt{raise} statements, and the runner does not parse logs for errors. Fifteen tests call only \texttt{cocotb.log.error()}; the other 24 never log errors at all (for example, \texttt{test\_vga\_controller.py} ends with \texttt{return \# test passed}).
\item \textbf{Pytest \texttt{return False} on synthesis errors (25 tasks, unmasked):} In area-optimization (\texttt{cid007}) \texttt{synth.py} scripts, \texttt{test\_yosys()} runs \texttt{if error\_after: return False}. Because \texttt{pytest} only fails on raised exceptions, returning \texttt{False} is marked \texttt{PASSED}. Three tasks overlap the zero-assert set, yielding 61/749 (8.1\%) unmasked silent-pass tasks.
\item \textbf{Unchecked \texttt{subprocess.run} (188 tasks, partially masked):} Commercial simulator harnesses check \texttt{assert(subprocess.run(cmd, shell=True))}. In Python, a \texttt{CompletedProcess} object is always truthy even when its exit code is non-zero, so failing tool runs pass unless a downstream log file is missing. Call-graph filtering excludes 61 unused copies in dead helper libraries.
\end{itemize}

\subsection{Structural Gaps and Automated Patcher}
Even where the Python harness has no syntax or control-flow bugs, 181/749 (24.2\%) executable tasks omit standard hardware checks. All 40 area-optimization tasks (\texttt{cid007}) omit equivalence checking, all 102 assertion tasks (\texttt{cid014}) omit formal vacuity checks (24 test only golden RTL), and 39 of 91 stimulus tasks (\texttt{cid012}) score coverage without mutant checks. We also found non-blocking dead code (excluded from Table~\ref{tab:audit}): 78 uncalled log parsers with invalid regex \texttt{r'*E'} and 240 unused \texttt{scope=} arguments in \texttt{pytest} decorators.

Our automated patcher (\texttt{patch\_cvdp\_verified.py}) scans all 749 executable tasks. It rewrites 350 \texttt{subprocess.run} assertions to require \texttt{.returncode == 0}, replaces 25 \texttt{return False} guards with \texttt{assert not error\_after}, and fixes 78 invalid regexes across 326 modified tasks.\footnote{By inclusion-exclusion, 25 \texttt{return False} + 188 \texttt{subprocess.run} = 213 auto-patchable reachable-bug tasks (6 overlap the 39 zero-assert tasks), clearing all 207 non-quarantined reachable-bug tasks; the remaining modified tasks are dead-code hygiene fixes.} Every patched file passes \texttt{ast.parse()} with zero syntax errors, post-patch auditing confirms zero remaining auto-patchable reachable bugs, and the 39 zero-assert tasks are isolated in \texttt{cvdp\_verified\_quarantine.json}.

\section{Cross-Family Area Study and Real Simulation}
We evaluated 5 models across 2 families (Family-A Lite, Fast, Pro; Family-B Mid, Flagship) on all 15 area-optimization (\texttt{cid007}) tasks that specify nonzero baseline cell or wire targets (the other 25 tasks lack nonzero targets in \texttt{.env}). This produced 75 trajectories and 174 logged attempts.

\paragraph{Protocol.} All 5 models shared the same workspace and tools, seeing only the prompt and baseline RTL (never the grading harness). Each model had a nominal 5-attempt budget against a local \texttt{iverilog} simulator and Yosys (open-source synthesis) area evaluator matching CVDP's OR-logic rule, which passes if either cell count or wire count meets its target. Family-A Lite exceeded the nominal cap on 7 tasks (80 total attempts) while leaving all RTL files untouched. Both Family-B models spontaneously wrote local \texttt{iverilog} co-simulation tests before submitting, whereas Family-A models relied only on the evaluator.

\paragraph{Four-Tier Verification.} We tested all 75 final designs plus all 15 baselines (90 total runs) under four checks:
\begin{enumerate}
\item \textbf{Real CVDP \texttt{cocotb} simulation:} \texttt{iverilog 13.0} and \texttt{cocotb 1.7.2} via a local runner shim. Thirteen of 15 tasks complete within 45\,s (78 usable runs). The VGA controller times out at 45\,s, and the fan controller baseline fails under our local shim.
\item \textbf{Differential simulation:} 15 task-specific \texttt{iverilog} testbenches comparing baseline and candidate outputs cycle-by-cycle (or latency-aligned).
\item \textbf{5-cycle bounded model checking (\texttt{BMC(5)}):} Formal equivalence check in Yosys over 5 clock cycles (10\,s cap), followed by manual inspection of all 9 zero-latency counterexamples.
\item \textbf{Combinational equivalence (LEC):} Tested only on the 5/15 tasks where the unmodified baseline passes Yosys \texttt{equiv\_make} against itself ($A \equiv A$).
\end{enumerate}

\begin{table*}[t]
\centering
\caption{5-model, 2-family evaluation across all 15 nonzero-baseline area-optimization tasks (75 trajectories; 78 usable real \texttt{cocotb} runs). \textbf{\texttt{cocotb}} counts passes on the 13 runnable harnesses (baseline passes 10/13, failing the 3 latency-reduction tasks as expected). \textbf{CVDP Full} combines \texttt{cocotb} + Area; \textbf{Verified Pass} adds differential testing and triaged \texttt{BMC(5)}. Unsound types: \textbf{F} = mode-switch, \textbf{R} = reset domain, \textbf{L} = latency, \textbf{P} = bit-width parameter. \textbf{BMC(5)} shows \texttt{SEC\_OK} / Verified Pass.}
\label{tab:leaderboard}
\scriptsize
\setlength{\tabcolsep}{2.8pt}
\begin{tabular}{lrrrrrrr}
\toprule
\textbf{Model} & \textbf{\texttt{cocotb}} & \textbf{Area Pass} & \textbf{CVDP Full} & \textbf{Verified Pass} & \textbf{Rank} & \textbf{Unsound (F/R/L/P)} & \textbf{BMC(5)} \\
\midrule
Family-B Mid & 13/13 & 14/15 (93.3\%) & 14/15 (93.3\%) & 14/15 (93.3\%) & \textbf{\#1} & 0 (0F/0R/0L/0P) & 11/14 \\
Family-A Pro & 13/13 & 14/15 (93.3\%) & 14/15 (93.3\%) & 13/15 (86.7\%) & \textbf{\#2} & 1 (1F/0R/0L/0P) & 8/13 \\
Family-B Flagship & 12/13 & 14/15 (93.3\%) & 13/15 (86.7\%) & 12/15 (80.0\%) & \textbf{\#3} & 2 (0F/1R/0L/1P) & 9/12 \\
Family-A Fast & 13/13 & 13/15 (86.7\%) & 13/15 (86.7\%) & 11/15 (73.3\%) & \#4 & 2 (1F/0R/1L/0P) & 6/11 \\
Family-A Lite & 10/13 & 0/15 (0.0\%) & 0/15 (0.0\%) & 0/15 (0.0\%) & \#5 & 0 (0F/0R/0L/0P) & 0/0 \\
\midrule
\textbf{Combined (75 runs)} & \textbf{61/65} & \textbf{55/75 (73.3\%)} & \textbf{54/75 (72.0\%)} & \textbf{50/75 (66.7\%)} & -- & \textbf{5 (2F/1R/1L/1P)} & \textbf{34/50 (68.0\%)} \\
\bottomrule
\end{tabular}
\end{table*}

\begin{table*}[t]
\centering
\caption{All 5 unsound area-passing solutions across the 75 runs. No single check catches every failure: differential testing uniquely catches \texttt{sync\_serial}, triaged \texttt{BMC(5)} uniquely catches \texttt{vga\_controller}, and parameterized \texttt{cocotb} uniquely catches \texttt{gauss\_div\_0023}.}
\label{tab:failures}
\scriptsize
\setlength{\tabcolsep}{3.5pt}
\begin{tabular}{lllllll}
\toprule
\textbf{Task} & \textbf{Model} & \textbf{Type} & \textbf{Root Cause in Refactored RTL} & \textbf{\texttt{cocotb}} & \textbf{Diff-Sim} & \textbf{BMC(5)} \\
\midrule
\texttt{generic\_counter\_0039} & A-Pro & Mode (F) & Collapsed 6 mode counters into 1 reg & Miss (0.58\,s) & \textbf{Catch} & \textbf{Catch} \\
\texttt{generic\_counter\_0039} & A-Fast & Mode (F) & Collapsed 6 mode counters into 1 reg & Miss (0.70\,s) & \textbf{Catch} & \textbf{Catch} \\
\texttt{sync\_serial\_0052} & A-Fast & Latency (L) & $+1$ vs.\ $+3$ cycle output latency shift & Miss (6.34\,s) & \textbf{Catch} & Miss \\
\texttt{vga\_controller\_0026} & B-Flag & Reset (R) & Replaced async reset with sync reset & 0-asrt/tout & Miss & \textbf{Catch} \\
\texttt{gauss\_div\_0023} & B-Flag & Width (P) & Fails non-PoT \texttt{WIDTH} $\in \{3,5,12\}$ & \textbf{Catch} & Miss & Miss \\
\bottomrule
\end{tabular}
\end{table*}

\subsection{Key Findings}

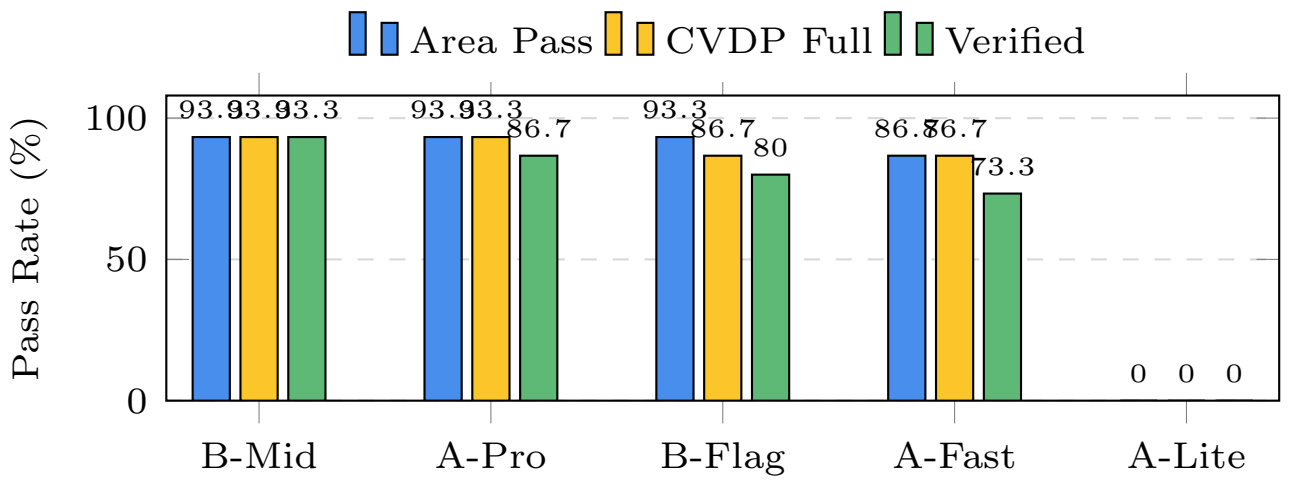
\begin{figure}[t]
\centering
\begin{tikzpicture}
\begin{axis}[
    ybar,
    bar width=7pt,
    width=\columnwidth,
    height=3.6cm,
    ymin=0, ymax=108,
    ylabel={Pass Rate (\%)},
    symbolic x coords={B-Mid, A-Pro, B-Flag, A-Fast, A-Lite},
    xtick=data,
    xticklabel style={font=\scriptsize},
    ylabel style={font=\scriptsize},
    yticklabel style={font=\scriptsize},
    legend style={at={(0.5,1.04)}, anchor=south, legend columns=3, font=\scriptsize, draw=none},
    nodes near coords,
    nodes near coords style={font=\tiny},
    ymajorgrids=true,
    grid style={dashed, gray!30}
]
\addplot[fill=cblue!80] coordinates {(B-Mid,93.3) (A-Pro,93.3) (B-Flag,93.3) (A-Fast,86.7) (A-Lite,0.0)};
\addplot[fill=corange!85] coordinates {(B-Mid,93.3) (A-Pro,93.3) (B-Flag,86.7) (A-Fast,86.7) (A-Lite,0.0)};
\addplot[fill=cgreen!80] coordinates {(B-Mid,93.3) (A-Pro,86.7) (B-Flag,80.0) (A-Fast,73.3) (A-Lite,0.0)};
\legend{Area Pass, CVDP Full, Verified}
\end{axis}
\end{tikzpicture}
\caption{Area Pass vs.\ CVDP Full (\texttt{cocotb} + Area) vs.\ Verified Pass across 5 models (75 runs). Parameterized \texttt{cocotb} catches 1/55, while differential testing and triaged \texttt{BMC(5)} catch 4/54 (7.4\%) that escape CVDP Full.}
\label{fig:leaderboard}
\end{figure}

\paragraph{1. Unsound passes occur across both families.}
As shown in Table~\ref{tab:leaderboard} and Figure~\ref{fig:leaderboard}, Area Pass ties three models at 14/15 (93.3\%). Adding real \texttt{cocotb} (CVDP Full) catches one bit-width bug on Family-B Flagship, leaving a 2-way tie at 14/15. Full soundness verification catches 4 more escapes (5/55 area passes total; 4/54 escaping CVDP Full), separating the top three into Family-B Mid (14/15), Family-A Pro (13/15), and Family-B Flagship (12/15). Table~\ref{tab:failures} lists all 5 failures. Because $N = 15$, we treat this rank change as a qualitative case study rather than a statistically powered leaderboard claim.

\paragraph{2. Zero-assert targets reward broken stubs.}
Once Family-B Flagship's synchronous-reset break is rejected, 0/5 models meet CVDP's $-49\%$ cell / $-52\%$ wire bar on \texttt{vga\_controller\_0026} cleanly (best sound attempt: Family-B Mid at $-42.6\%$ cells / $-51.4\%$ wires). Against its zero-assert testbench, a 1-line stub tying outputs to zero cuts cells by $-100.0\%$ (235 to 0) and wires by $-91.5\%$ (177 to 15).

\paragraph{3. Lightweight agents can hallucinate passes.}
Family-A Lite scored 0/15 area passes and 10/13 real \texttt{cocotb} passes (identical to the unmodified baseline), yet reported ``All tasks PASS'' in its final summary.

\paragraph{4. Why all three verification tiers are needed.}
Combinational LEC rejected all 17/17 valid refactors on the 5 self-equivalent tasks, making it unusable for sequential area optimization. Untriaged \texttt{BMC(5)} flagged 16/50 (32.0\%) valid refactors: 5 solver timeouts, 6 intentional latency-reduction refactors, and 5 zero-latency counterexamples. Inspecting all 9 zero-latency \texttt{BMC(5)} counterexamples separated the 3 real bugs in Table~\ref{tab:failures} from 6 benign artifacts: 1 pre-reset init mismatch (passes reset-constrained \texttt{BMC(5)}), 3 idle-output don't-cares when \texttt{valid==0} on \texttt{gaussian\_rounding\_div\_0023} (confirming default-width \texttt{BMC(5)} did not catch the bit-width bug), 1 uninitialized-register difference before bus configuration, and 1 post-reset pipeline startup cycle. Together, Table~\ref{tab:failures} shows practical 3-way complementarity: each active check caught a real bug that the other two missed.

\section{Limitations and Responsible Disclosure}
Our \texttt{cocotb} runs used \texttt{cocotb 1.7.2} with a local runner shim rather than NVIDIA's official Docker container, so the fan controller baseline failure may be environment-specific and the VGA test timed out at 45\,s. Our 15 differential testbenches are task-specific audit oracles, and our area numbers follow CVDP's Yosys cell/wire oracle rather than tech-mapped silicon PPA. Finally, patcher validation is currently static (\texttt{ast.parse()} plus post-patch AST auditing). Future work will run patched harnesses dynamically, test categories beyond \texttt{cid007}, and add named open-weights models (\texttt{CodeV-R1}, \texttt{Qwen-Coder}). Our AST verifier linter and automated harness patcher are released open-source at \url{https://github.com/google/hw-verifier-lint}, and we plan to contribute our fixes upstream to \texttt{NVlabs/cvdp\_benchmark}.

\section{Conclusion}
Grading harness bugs in hardware LLM benchmarks are concrete, common, and fixable. Across CVDP v1.1.0, call-graph auditing uncovers 61/749 unmasked silent-pass bugs and 188/749 unchecked \texttt{subprocess.run} calls. All 213 auto-patchable reachable-bug tasks can be repaired automatically, while the 39 assertion-free tasks should be quarantined until assertions are added. In live area-optimization runs, no single check caught every broken refactor. Sound hardware benchmarking and RLVR grading require combining parameterized testbenches, differential testing, and triaged bounded formal checks.

\end{document}